\documentclass[aps,prl,twocolumn,superscriptaddress,amsmath,amssymb,floatfix]{revtex4-2}
\usepackage{graphicx}
\usepackage{xcolor}
\usepackage{bm}
\usepackage[colorlinks=true,allcolors=blue]{hyperref}

\begin{document}

\title{Classes of metamaterials generated by recursive cell division}

\author{Alexei Vazquez}
\email{alexei@nodeslinks.com}
\affiliation{Nodes \& Links Ltd, Salisbury House, Station Road, Cambridge, CB1 2LA, UK}

\date{\today}

\begin{abstract}
The physical properties of metamaterials depend on a balance between their fine structure and
their long-range features. Periodic lattices are stiff because straight lines of struts span
them. Quasicrystals are ordered without being periodic. Scale-rich metamaterials are
disordered and bend under load. We ask what classes of materials exist given the interplay
between structural order and the alignment of struts into straight spanning lines. We generate
material designs by recursive cell division. We cut each cell at a fraction $r_0$ of its length
from one of its two ends. The value of $r_0$ sets the order class, but the rule that chooses
the end determines the alignment class, and the alignment class determines the elasticity. As a
corollary, the golden split gives two quasicrystals with the same Bragg peaks. Measured always
from the same end, it is threaded by spanning lines and stretch dominated. Measured from the end
that avoids crossings, it has a single spanning line and is bending dominated. In that case, for slender frameworks, the
share of the stiffness carried by stretching vanishes as $T^{-1/2}$ with the number of cuts $T$.
Beyond elasticity, waves of a scalar field on the wires follow the order class alone, whereas
spin waves in magnetic wire networks depend on both classes.
\end{abstract}

\maketitle

\begin{figure}[b]
\includegraphics[width=\columnwidth]{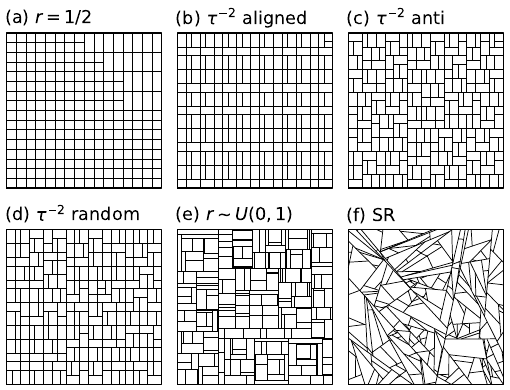}
\caption{Divisions of the unit square after $T=233$ cuts. (a)--(e) The largest cell is cut
perpendicular to its long side. (a) Periodic grid, $r_0=1/2$. (b)--(d) Golden split
$r_0=\tau^{-2}$, with $r_0$ always on the low side (aligned), on the side that avoids
X-crossings (anti-aligned), and on a random side. (e) Uniform split, $r\sim U(0,1)$. (f)
Scale-rich rule (SR): cell picked by area, cut through a uniform point at a uniform angle.}
\label{fig:div}
\end{figure}

The physical properties of metamaterials depend on a balance between their fine structure and
their long-range features. A periodic lattice of struts is stiff because straight lines of
struts span it and carry load by stretching~\cite{deshpande2001}. A quasicrystal is ordered
without being periodic and diffracts with sharp Bragg peaks~\cite{shechtman1984}. Examples are the
quasicrystalline frameworks built on Penrose and other parallelogram tilings, which are Maxwell
lattices whose mechanics follow from the tiling~\cite{stenull2014,zhou2019}. Scale-rich
metamaterials~\cite{both2026} are disordered instead. They are grown by recursive random cell
division, have ligaments of all lengths and few lines that span the sample, and carry load
mainly by bending.

These examples suggest two distinct classifications. One is order, as determined by
diffraction. Order can be periodic, quasiperiodic or disordered (absence of order). The other
is alignment, as determined by whether struts join into straight lines that span the sample.
If the number $m$ of spanning lines grows with the number of cuts $T$ as $m\propto T^{\mu}$,
a framework is aligned for $\mu=1/2$, the largest value when cells have comparable sizes,
non-aligned for $\mu=0$, and partially aligned in between. Alignment fixes how a framework carries load. A grid of bars is stiff because every bar that
runs from edge to edge must stretch; the same bars with staggered ends, like bricks in a wall,
yield by bending at the joints. Formally, a framework is stretch dominated if its stiffness survives when the rigid joints are replaced by pins, and
bending dominated if it does not~\cite{deshpande2001}; spanning lines are what survive. In the
periodic and scale-rich examples order and alignment go together: the periodic lattice is
aligned, the scale-rich metamaterial non-aligned. We ask whether the order class of a
framework fixes its alignment class, and with it the elasticity. Quasiperiodic order is the
critical case. Order requires a rule that repeats itself, repeated cuts line up across
neighbouring cells, and lined-up cuts join into spanning lines, so one may expect quasicrystals
to be aligned and stretch dominated.

Recursive cell division contains the three order classes in one model. It belongs to Cowan's
family of iterated cell divisions~\cite{cowan2010}, defined by which cell is cut, where and at
what angle. Scale-rich metamaterials cut a cell through a random point at a random angle. If
instead each cut lies at a fixed fraction $r_0$ of the cell length, measured from one of the
two sides of the cell, the family contains the periodic grid ($r_0=1/2$) and quasiperiodic
tilings~\cite{baake2013,smilansky2020}. The rule then has two parts, the value of $r_0$ and
the side from which it is measured, and we vary them independently. We treat the order with
the number theory of substitution tilings. We connect alignment to mechanics with an exact
result: for a framework of horizontal and vertical bars with pinned joints, the stiffness
counts the straight lines that span the sample. Finally, we sort other properties by the class
that sets them.

\textit{Rules.}---We grow a division of the unit square by $T$ cuts (Fig.~\ref{fig:div}). At
each step the cell of largest area is cut (ties by birth order), perpendicular to its long side
(squares vertically), so all cells stay rectangles. Each cut is a ligament whose two ends lie
on existing ligaments, its hosts, where they form T-junctions. The cut lies at a fraction
$r_0$ of the cell length from one side, so the daughter on that side receives the area
fraction $r_0$ and the other $1-r_0$. The side rule chooses that side, i.e.\ the end of the cell from which $r_0$ is measured; a cut
a third of the way from the left differs from one a third of the way from the right:
\emph{aligned}, always the low side (left or bottom);
\emph{random}, a fair coin;
\emph{anti-aligned}, the side that forms fewer X-crossings. An X-crossing is a cut end that
lands on a junction already present on the host from the other side, so that two cuts continue
each other across the host. Ties go to the low side, so the rule is deterministic.
For $r_0=1/2$ both sides coincide; the periodic grid has no anti-aligned version, and the
anti-aligned rule concerns non-periodic order only. As a random reference, the uniform split
$r\sim U(0,1)$ draws a new fraction for every cut; it is the split law induced by the
scale-rich rule~\cite{vazquez2026div}.

With the largest cell cut first and $r_0$ fixed, every cell area has the form
$r_0^{a}(1-r_0)^{b}$, and all cells lie within a fixed size window: the largest is at most
$1/\min(r_0,1-r_0)$ times the smallest, for every side rule. The cells take finitely many
shapes when both fractions are powers of a single number, $r_0=\theta^{-p}$ and
$1-r_0=\theta^{-q}$, with coprime integers $p\ge q\ge1$ and $\theta>1$ a root of
\begin{equation}
x^{p}-x^{p-q}-1=0 .
\label{eq:theta}
\end{equation}
The order then depends on the arithmetic of $\theta$, and in particular on whether $\theta$ is
a Pisot number: an algebraic integer larger than one whose other roots, its Galois conjugates,
all lie inside the unit circle. The golden mean $\tau$ is the best-known example. For $p\le7$
the only rational case is the periodic grid ($p=q=1$, $\theta=2$), and $\theta$ is an
irrational Pisot number for $(p,q)=(2,1)$, $(3,1)$, $(3,2)$, $(4,1)$ and $(5,1)$. These give
$\tau$, $1.466$, the plastic number $\rho$, $1.380$, and again $\rho$, since
$x^{5}-x^{4}-1=(x^{2}-x+1)(x^{3}-x-1)$~\cite{siegel1944}. The five Pisot splits have between
three and six cell shapes up to similarity. The other $(p,q)$ give non-Pisot $\theta$, and an
incommensurate $r_0$, such as $0.3$, gives a number of shapes that grows with $T$, unlike
the incommensurable substitution tilings, whose finitely many shapes appear at infinitely many
scales~\cite{smilansky2020}.

\textit{Order.}---Every junction coordinate is a finite sum of powers $\theta^{-k}$ multiplied
by $r_0$ or $1-r_0$, so all coordinates belong to the ring $\mathbb Z[\theta]$. Replacing
$\theta$ by one of its conjugates maps each coordinate to a shadow coordinate. For Pisot
$\theta$ the shadows, measured in units of the smallest cell, stay bounded, because the sum of
powers of a conjugate of modulus below one converges. Together with the size window, this makes
the junction set a Meyer set: its points, and the differences between them, are uniformly
separated, and they fill the plane without large holes. Meyer sets diffract like quasicrystals,
with a relatively dense set of Bragg peaks of positive intensity~\cite{strungaru2005}, as in the Pisot
substitution tilings~\cite{bombieri1986,solomyak1997}. The argument uses only the arithmetic of
the coordinates, not where each cut was placed, so it holds for every side rule. It fails for
non-Pisot $\theta$, whose conjugates are not all inside the unit circle, and when cells are
picked by area, which removes the size window.

\begin{figure*}[t]
\includegraphics[width=\textwidth]{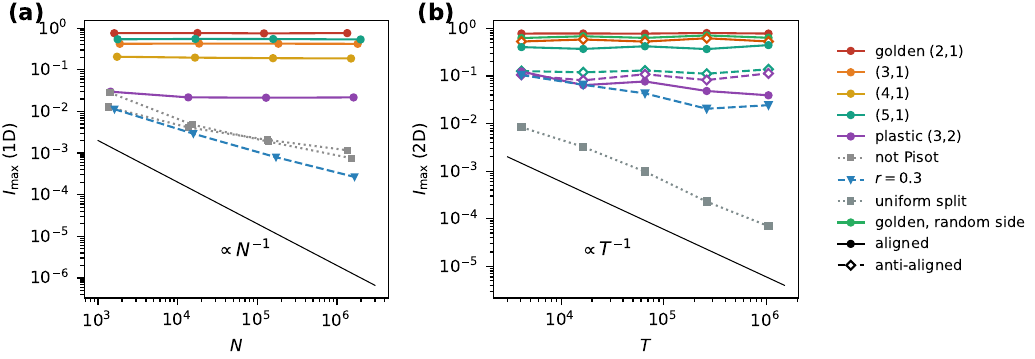}
\caption{Weight of the brightest diffraction peak, $I_{\max}=\max_q S(q)/N$, searched over
$q/2\pi\in[0.25,2]\,N$ (1D) or $[0.25,2]\,T^{1/2}$ (2D, along an axis), around the inverse
mean spacing. A Bragg peak keeps $I_{\max}$ constant; a diffuse spectrum follows the lines
$\propto N^{-1}$ ($T^{-1}$). (a) One-dimensional split sequences with $N$ points, the factors of
the aligned grids. (b) Junction sets of the two-dimensional divisions after $T$ cuts; filled
symbols aligned, open symbols anti-aligned.}
\label{fig:order}
\end{figure*}

We test this through the weight of the brightest peak, $I_{\max}=\max_q S(q)/N$, where
$S(q)=N^{-1}|\sum_j e^{iqx_j}|^{2}$ is the structure factor of $N$ points on a line. A Bragg
peak keeps $I_{\max}$ finite as $N$ grows, whereas a diffuse spectrum gives
$I_{\max}\propto N^{-1}$. In one dimension [Fig.~\ref{fig:order}(a)] every Pisot split keeps a
constant weight over three decades of $N$, while the non-Pisot and incommensurate splits decay
toward the diffuse level. The arithmetic decides whether peaks exist, not how bright they are:
the $(5,1)$ and plastic $(3,2)$ splits share $\theta$, yet their weights differ by a factor
$25$, set by the shape of each substitution's window in shadow space~\cite{baake2013}. In two
dimensions [Fig.~\ref{fig:order}(b)] the brightest peaks lie along the axes. The anti-aligned
weights are lower than the aligned ones but stay constant up to $T=10^{6}$. The side rule
changes the intensities of the Bragg peaks, not their presence.

\begin{figure*}[t]
\includegraphics[width=\textwidth]{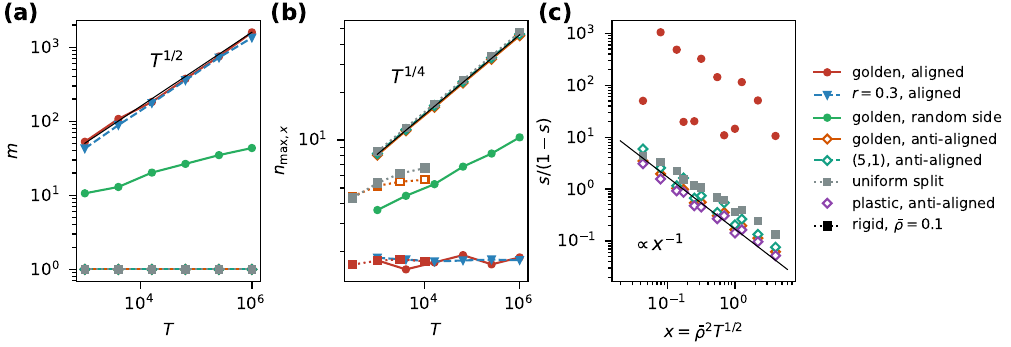}
\caption{(a) Number $m$ of straight lines spanning the square. (b) Index $n=c_0/c$ along $x$:
largest possible value from the pinned stiffness, Eq.~(\ref{eq:nmax}) (lines), and value with
rigid joints at $\bar\rho=0.1$ (squares). (c) Stretching share $s=C^{\rm pin}/C$ of the
rigid-joint stiffness (trace), for $\bar\rho=0.05$, $0.1$, $0.2$ and $T=300$--$10^{4}$; line:
Eq.~(\ref{eq:share}), shown for the anti-aligned splits. Open symbols: anti-aligned.}
\label{fig:mech}
\end{figure*}

\textit{Aligned divisions are grids.}---The aligned rule creates straight load paths for a
simple reason: the position of each cut depends only on the extent of the cell across the
cut. A horizontal cut of a cell spanning heights $[y_0,y_0+h]$ lies at $y_0+r_0h$, whatever the
width of the cell, and vertical cuts never change the heights of a cell. Consider the cells of
a horizontal row, which all span the same $[y_0,y_0+h]$. Each of them is eventually cut
horizontally, always at the same height $y_0+r_0h$, so the row splits into two rows along a
line that crosses its whole width. By induction on the rows and, in the same way, on the
columns, the tessellation is a partially refined product $X\times Y$ of two one-dimensional
$r_0$-sequences, each with $(1.1$--$1.3)\,T^{1/2}$ coordinates. Its order is that of its
one-dimensional factors [Fig.~\ref{fig:order}(a)]. Its completed lines span the sample, and
their number $m$ grows as $m\propto T^{\mu}$ with exponent $\mu=1/2$ [Fig.~\ref{fig:mech}(a)];
bounds above and below by multiples of $T^{1/2}$ follow from the size window of the
cells~\cite{supp}. Aligned divisions are therefore in the aligned class whatever their order. The grid requires the same
side in every cell, not the largest-first pick: picking cells by area keeps the spanning
lines.

\textit{Anti-aligned divisions.}---The anti-aligned rule continues a cut across its host only
when both candidate positions would form an X-crossing. Crossings therefore still occur, but at
a minority of the ligament ends, whereas in aligned divisions they occur at nearly all of them.
In our divisions no line other than the first cut ever spans the sample: $m=1$, so $\mu=0$, for all five
Pisot splits up to $T=10^{6}$, and the longest other straight line is the second cut at every
$T$. This is an observation, not a theorem. Anti-aligned divisions are therefore in the
non-aligned class, together with the uniform split and the scale-rich rule. The random side is
partially aligned, with $\mu\approx0.2$.

\textit{Exact pinned stiffness.}---To connect lines with stiffness, we treat the ligaments as
elastic bars of thickness $\lambda$ and Young's modulus $E$, the frame of the square included,
and tile the division periodically. With pinned joints the bars resist only stretching. A
horizontal bar then constrains only the horizontal displacements of its two ends, and a
vertical bar only the vertical ones~\cite{bolker1979}. Under a horizontal strain
$\varepsilon_{xx}$, a horizontal straight line that ends on vertical bars translates rigidly at
no cost, because vertical bars do not resist horizontal motion; only a line that spans the
period must stretch. Each spanning line contributes $E\lambda$, however many bars it is made of,
and shear costs nothing. Per unit area,
\begin{equation}
C^{\rm pin}_{11}=E\lambda\,(m_h+1),\quad C^{\rm pin}_{22}=E\lambda\,(m_v+1),\quad C^{\rm pin}_{66}=0,
\label{eq:Cpin}
\end{equation}
where $m_h$ and $m_v$ count the horizontal and vertical spanning lines and the $1$ is the
frame. Nothing else enters, neither the number of bars nor their lengths: the count of spanning
lines is the pinned stiffness. Equation~(\ref{eq:Cpin}) agrees to machine precision with finite-element calculations
for aligned, random-side and anti-aligned divisions~\cite{supp}.

The stiffness sets the speed $c$ of long-wavelength sound. We measure it by the index
$n=c_0/c$, where $c_0$ is the sound speed in the solid of the ligaments; a large $n$ means a
slow, compliant material. With the areal density of solid $\bar\rho=\lambda L_{\rm tot}$, where
$L_{\rm tot}\propto T^{1/2}$ is the total ligament length, Eq.~(\ref{eq:Cpin}) gives the
largest possible index along $x$,
\begin{equation}
n_{\max,x}^{2}=\frac{E\bar\rho}{C^{\rm pin}_{11}}=\frac{L_{\rm tot}}{m_h+1}\propto T^{1/2-\mu},
\label{eq:nmax}
\end{equation}
at any density. Rigid joints only add stiffness, so they lower $n$ below this ceiling.
Equation~(\ref{eq:nmax}) ties the elasticity to the alignment class alone. The aligned class,
$\mu=1/2$, has a ceiling that does not grow with $T$. The non-aligned class, $\mu=0$, has a
ceiling that grows as $T^{1/4}$, for anti-aligned quasicrystals and random tessellations alike
[Fig.~\ref{fig:mech}(b)].

\textit{Stretching share.}---Rigid joints add a bending term to the stretching term, $C\simeq
C^{\rm pin}+C^{\rm b}$. The stretching share $s=C^{\rm pin}/C$ is the fraction of the stiffness
that survives when the joints are pinned. It tends to one in a stretch-dominated framework and
to zero in a bending-dominated one~\cite{deshpande2001}. Its dependence on size follows from
scaling. The cells of a fixed-$r_0$ division stay in a fixed size window, so ligament segments
have length $\ell\propto T^{-1/2}$ and thickness $\lambda=\bar\rho/L_{\rm tot}\propto
\bar\rho\,T^{-1/2}$. Their bending gives $C^{\rm b}\propto E(\lambda/\ell)^{3}\propto
E\bar\rho^{3}$, independent of $T$, while Eq.~(\ref{eq:Cpin}) gives $C^{\rm pin}\propto
E\bar\rho\,(m+1)/L_{\rm tot}$. For $m=1$,
\begin{equation}
\frac{s}{1-s}=\frac{C^{\rm pin}}{C^{\rm b}}\propto\frac{1}{\bar\rho^{2}L_{\rm tot}}
\propto\frac{1}{\bar\rho^{2}T^{1/2}} .
\label{eq:share}
\end{equation}
For aligned divisions $m+1\propto L_{\rm tot}$, so $C^{\rm pin}\propto E\bar\rho$ does not vanish
with $T$, and $s$ stays close to one. The excess $C-C^{\rm pin}$ is then not $\propto\bar\rho^{3}$,
because the incomplete parts of the grid lines also carry axial load through the rigid joints,
and Eq.~(\ref{eq:share}) does not apply.

Figure~\ref{fig:mech}(c) tests Eq.~(\ref{eq:share}) with a rigid-joint beam
model~\cite{supp}. Aligned divisions keep $s>0.9$ at every size: their index sits at its
ceiling, and they are stretch dominated. For the three anti-aligned Pisot splits, and for the
random uniform split, the data follow $s/(1-s)\propto x^{-1}$ with $x=\bar\rho^{2}T^{1/2}$
approximately. The dependence on $T$ matches Eq.~(\ref{eq:share}), with fitted exponents
between $-0.5$ and $-0.6$; the dependence on density is weaker, $\bar\rho^{-1.6}$, probably
because of the same axial load in incomplete lines~\cite{supp}. The stretching
share vanishes as the division is refined, and the index grows much more slowly than its
ceiling [Fig.~\ref{fig:mech}(b)]. At $\bar\rho=0.1$ and $T=10^{4}$, stretching carries $14\%$
of the stiffness of the golden anti-aligned division and $94\%$ of the aligned one. The
non-aligned class is therefore bending dominated, whether the division is quasiperiodic or
random.
This conclusion does not rest on the frame of the square: thinning the frame a thousandfold
changes their index by less than $20\%$.

\textit{Finite thickness.}---Real ligaments have a thickness, which limits the result in two
ways. Both limits are densities nearly independent of $T$, because all lengths scale as
$T^{-1/2}$.
First, beam theory needs segments longer than they are thick. The anti-aligned rule moves cuts
away from the cuts on the other side of the host, which creates short host segments. Segments
shorter than three thicknesses stay below $3\%$ for $\bar\rho\le0.1$ in all three
anti-aligned splits, and for $\bar\rho\le0.2$ in the golden one; shear-deformable (Timoshenko)
beams change $n$ by at most $3\%$ at $\bar\rho=0.2$~\cite{supp}. Second, two cuts that meet a
host from opposite sides a small distance $\delta$ apart form a jogged line, which carries load
like a straight one when $\delta$ is comparable to $\lambda$. The Meyer property keeps $\delta$
above a minimum, but the minimum is small for the plastic splits. Treating parallel ligaments
closer than $\lambda$ as one leaves $m=1$ up to $\bar\rho=0.5$ for the golden split and
$\bar\rho=0.25$ for the plastic ones, at every $T$ up to $10^{6}$. At higher densities
spanning lines reappear, and the division crosses over to the aligned class. The separation of
order and alignment therefore holds for slender frameworks: $\bar\rho\lesssim0.2$ for the
golden split and $\bar\rho\lesssim0.1$ for the plastic ones.

\textit{Network description.}---Scale-rich metamaterials have also been described by a dual
graph, with ligaments as nodes and junctions as links~\cite{vazquez2026sr}. This graph does not
distinguish the alignment classes. The degree of a ligament is proportional to its length, and
space filling gives $p_k\sim k^{-3}$ for every side rule ($K^{2}P(k\ge K)$ varies by less than a
factor $2.5$ over $K=4$--$96$), as local sampling of hosts gives for the random
rules~\cite{vazquez2026div}. Whether two collinear cuts continue each other across a host, which
separates the classes, is what the dual graph does not record.

\textit{Beyond elasticity.}---Order, measured by diffraction, records where the junctions sit.
Alignment records which cuts continue each other across a host. A property follows one class or both, depending on which feature it probes.
Waves of a scalar field on the wires, with junctions blind to the angles between wires, see only
the wire lengths, the connectivity and the cell areas. Examples are the order parameter of a
superconducting wire network in a magnetic field~\cite{degennes1981,alexander1983} and an
electron in a network of single-mode quantum wires. A deformation that bends every straight line
while keeping these quantities fixed changes the wave by a phase only, so their spectra, such as
the field dependence of the superconducting transition temperature, follow the order class
alone~\cite{supp}. Spin waves in magnetic nanowires are different, because the magnetisation
follows the wire direction~\cite{gaididei2014}. The in-plane precession passes a junction only
along a straight continuation, whereas the out-of-plane precession is shared by all the wires
that meet there. A mode then extends along a straight line until the line ends, which the
alignment class sets, or until random spacings of the junctions localise it, which the order
class sets. Linear spin-wave calculations confirm that both classes matter: non-aligned
divisions localise the modes, quasiperiodic or random, aligned divisions extend them, and among
aligned divisions only the ordered ones keep modes that occupy a fixed fraction of the network
as $T$ grows~\cite{supp}.

\textit{Conclusions.}---The properties of a metamaterial depend on how its fine structure is
organised at long range. Periodic lattices are aligned and stretch dominated, random
scale-rich metamaterials are non-aligned and bending dominated, and one may expect quasiperiodic
order, which also repeats a rule, to side with periodic order. We asked whether the order class
of a framework fixes its alignment class, and answered in recursive cell division, where the
two parts of the cut rule can be varied independently (Fig.~S2 of Ref.~\cite{supp}). The value
of $r_0$ sets the order class: Pisot values give Bragg peaks for every side rule. The side rule
sets the alignment class. The same side in every cell makes an exact grid of spanning lines,
$\mu=1/2$. The side that avoids lining up with other cuts leaves a single spanning line,
$\mu=0$. The alignment class sets the elasticity through the exact pinned stiffness: aligned
frameworks are stretch dominated, and in non-aligned ones the share of stiffness carried by
stretching vanishes as $T^{-1/2}$, quasiperiodic or random. The order class therefore does not
fix the alignment class: quasiperiodic order is compatible with both. The golden split gives two quasicrystals with the
same Bragg peaks, one threaded by spanning lines and stretch dominated, the other, in slender
frameworks, with a single spanning line and bending dominated. Order forces alignment only under the aligned rule, where the grid
structure makes it exact. For design, a quasicrystalline pattern does not commit a framework
to stretch-dominated mechanics, and the compliance of a random foam is available in an ordered,
reproducible architecture with three cell shapes. The choice reaches beyond stiffness: scalar waves on the wires
follow the order class, and spin waves follow both classes. Open questions are a proof that the
anti-aligned rule never completes a spanning line, elastic waves at wavelengths of the cell
size,
and divisions with more than two cut directions, the route to rotational
order~\cite{radin1994}. The order of a framework does not fix how it carries load; its straight
lines do.

\begin{acknowledgments}
All code is available at Ref.~\cite{code}.
\end{acknowledgments}

\onecolumngrid
\clearpage
\makeatletter\do@output@MVL{\global\c@page\@ne\thispagestyle{empty}}\makeatother
\setcounter{equation}{0}\setcounter{figure}{0}\setcounter{table}{0}\setcounter{section}{0}\setcounter{footnote}{0}
\renewcommand{\thetable}{S\arabic{table}}
\renewcommand{\theequation}{S\arabic{equation}}
\renewcommand{\thefigure}{S\arabic{figure}}
\begin{center}
{\large\bfseries Supplemental Material: Classes of metamaterials generated by recursive cell division}\\[2ex]
Alexei Vazquez$^{1,*}$\\[1ex]
{\small $^{1}$\textit{Nodes \& Links Ltd, Salisbury House, Station Road, Cambridge, CB1 2LA, UK}}
\end{center}
\renewcommand{\thefootnote}{\fnsymbol{footnote}}
\footnotetext[1]{alexei@nodeslinks.com}
\renewcommand{\thefootnote}{\arabic{footnote}}
\vspace{2ex}

All scripts and results are in \url{https://github.com/av2atgh/scalerich/tree/master/classes}:
\texttt{qdiv.py} (divisions), \texttt{mech3.py} (beam model, stretching share, Timoshenko),
\texttt{geo.py} and \texttt{snap.py} (slenderness, offsets, finite-thickness test),
\texttt{ceiling.py} (exact pinned ceiling), \texttt{supp\_fig.py} and \texttt{supp\_fig2.py} (Figs.~\ref{fig:steps} and \ref{fig:classes}).

\section{Recursive cell division}

\begin{figure}[h]
\includegraphics[width=\textwidth]{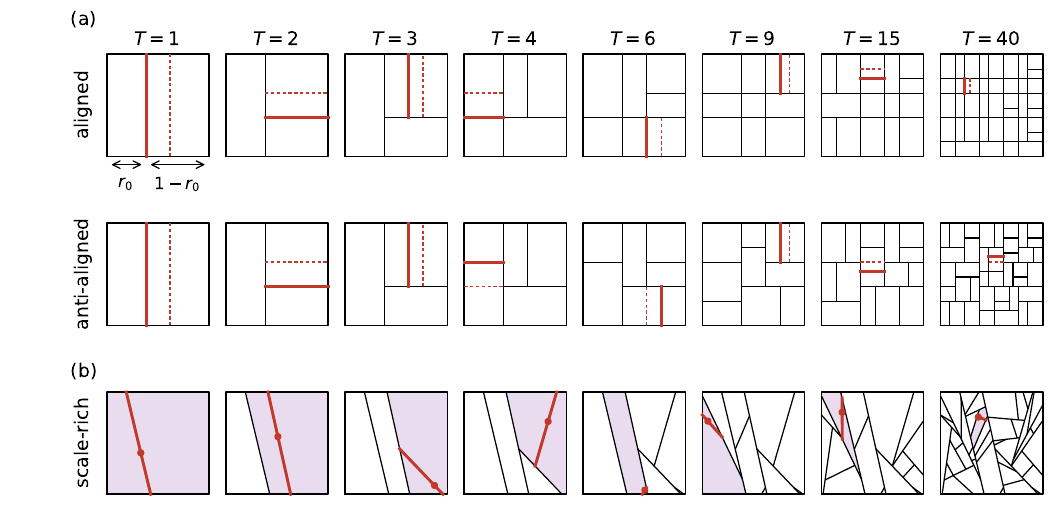}
\caption{Recursive cell division after $T$ cuts. (a) Golden split $r_0=\tau^{-2}$. At each
step the largest cell is cut perpendicular to its long side, at a fraction $r_0$ of its length
measured from one of its two ends. Red: the newest cut; dashed: the other candidate position.
Top, aligned rule: $r_0$ is always measured from the low end (left or bottom). Bottom,
anti-aligned rule: $r_0$ is measured from the end whose cut forms fewer X-crossings. The two
rows agree up to $T=3$; at $T=4$ the aligned cut would continue the cut of $T=2$ across the
first cut, and the anti-aligned rule takes the other position. (b) Scale-rich rule~\cite{S:both2026}.
At each step a point is drawn uniformly in the square (dot); the cell that contains it (shaded)
is cut along a line through the point at a uniformly random angle (red). Cells are therefore
picked with probability proportional to their area.}
\label{fig:steps}
\end{figure}

Figure~\ref{fig:steps} shows the first steps of the division of the unit square. Each cut is a
ligament that ends on two existing ligaments, its hosts, and forms a T-junction with each. Under
the aligned rule the cuts of neighbouring cells line up and join into straight lines that span
the square. Under the anti-aligned rule a cut moves to the other candidate position whenever
that avoids continuing a cut on the other side of a host.

\begin{figure}[h]
\includegraphics[width=0.85\textwidth]{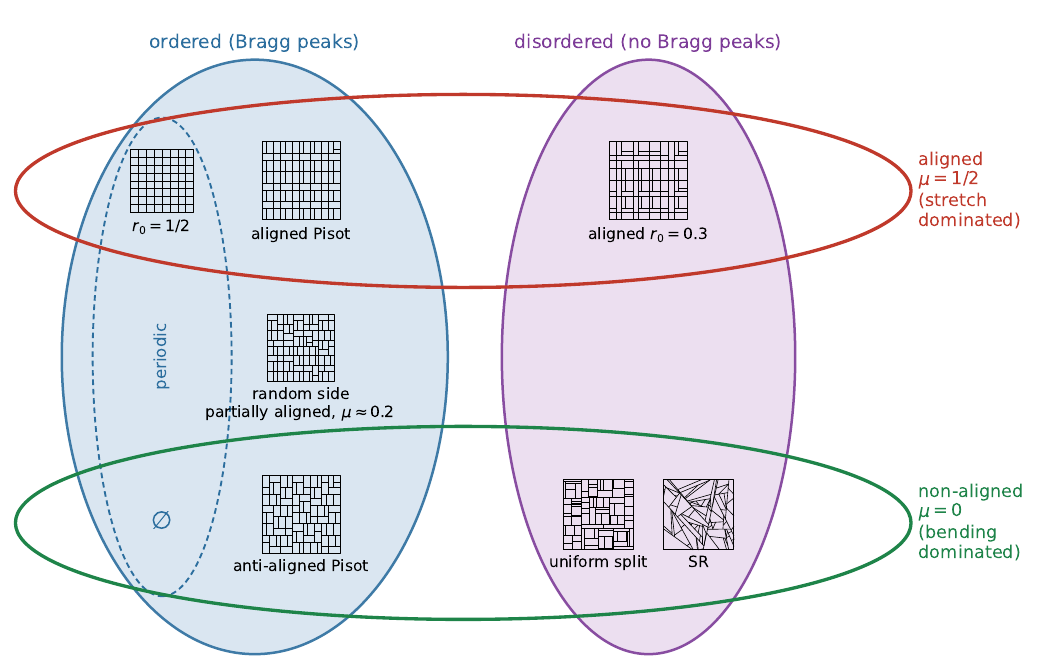}
\caption{Order and alignment classes of the divisions. Each oval is one property: ordered (Bragg
peaks) or disordered (no Bragg peaks), and aligned or non-aligned (number of spanning lines
$m\propto T^{\mu}$ with $\mu=1/2$ or $\mu=0$). Ordered and disordered exclude each other, as do
aligned and non-aligned, so the four overlaps are the four classes. All four are realised. The
alignment class sets the elasticity (in brackets): aligned frameworks are stretch dominated,
non-aligned ones bending dominated. The periodic grid ($r_0=1/2$, dashed sub-oval) has no
anti-aligned version, so periodic and non-aligned is empty. The random-side golden split is
ordered and partially aligned, $\mu\approx0.2$, between the two ovals; its stretching share was
not computed. Thumbnails after $T=89$ cuts ($T=63$ for $r_0=1/2$). Members of one overlap share a
class, not the values of their elastic constants.}
\label{fig:classes}
\end{figure}

Figure~\ref{fig:classes} places the divisions in the classes defined by the two properties.
The value of $r_0$ moves a division between the ordered and disordered ovals; the side rule
moves it between the aligned and non-aligned ovals. The anti-aligned Pisot splits share the
non-aligned class, and with it bending domination, with the random uniform split and the
scale-rich rule, but not the order class. Within that class they are less compliant: at $T=10^{3}$ and $\bar\rho=0.1$ their
rigid-joint index is $78$--$94\%$ of the scale-rich value, and the ratio falls with density.

\section{Scaling of the number of spanning lines}

Let $r_{\min}=\min(r_0,1-r_0)$ and let $m=m_h+m_v$ count the straight lines that span the unit
square, the frame excluded. We show that $m\propto T^{1/2}$ for the aligned rule and $m\lesssim
T^{1/2}$ for every side rule.

\textit{Lemma 1 (area window).} After $T$ cuts the $T+1$ cells have areas in $[r_{\min}A_{\max},
A_{\max}]$, with $A_{\max}$ the current largest area. Indeed, each cell was created by cutting
the largest cell of that moment, whose area is at least the current $A_{\max}$ because areas only
decrease, and it received at least the fraction $r_{\min}$ of it. Since the areas add up to one,
$1/(T+1)\le A_{\max}\le 1/[r_{\min}(T+1)]$.

\textit{Lemma 2 (aspect ratio).} Every cell has aspect ratio $\alpha$ (long side over short side)
at most $1/r_{\min}$. The square has $\alpha=1$. Cut a cell with sides $L\ge S$ and
$\alpha=L/S\le1/r_{\min}$ perpendicular to $L$; a daughter has sides $rL$ and $S$ with $r\ge
r_{\min}$. If $rL\ge S$ its aspect ratio is $rL/S\le\alpha$; otherwise it is $S/(rL)=1/(r\alpha)\le
1/r_{\min}$, because $\alpha\ge1$. The bound is attained (numerically, $2.618$ for the golden
split).

Together, every side $w$ of every cell satisfies
\begin{equation}
\frac{r_{\min}}{\sqrt{T+1}}\le w\le\frac{1}{r_{\min}\sqrt{T+1}} ,
\label{eq:wbounds}
\end{equation}
since $w^{2}$ lies between $A_{\min}/\alpha_{\max}\ge r_{\min}^{2}/(T+1)$ and
$A_{\max}\alpha_{\max}\le1/[r_{\min}^{2}(T+1)]$.

\textit{Upper bound, any side rule.} A vertical spanning line meets the bottom edge of the
square at a junction between two cells that touch that edge. These cells have widths at least
$w_{\min}$, so there are at most $1/w_{\min}$ of them and $m_v\le1/w_{\min}-1$. With the same
argument for $m_h$,
\begin{equation}
m\le2\left(\frac{\sqrt{T+1}}{r_{\min}}-1\right).
\label{eq:mup}
\end{equation}
Hence $\mu\le1/2$ for every side rule with fixed $r_0$.

\textit{Lower bound, aligned rule.} In the aligned rule the division is a partially refined
product of two one-dimensional $r_0$-splittings $X$ and $Y$ (Letter): every cell is $I\times J$
with $I$ a node of the splitting tree of $X$ and $J$ one of $Y$. Take a node $I$ of $X$ longer
than the largest current width $w_{\max}$. A cell of $x$-extent $I$ is removed either by a horizontal cut, which leaves two cells of
$x$-extent $I$, or by a vertical cut, always at the same point $x_0+r_0|I|$. The cells of
$x$-extent $I$ tile the strip $I\times[0,1]$, because the $x$-extents form a tree. No current
cell has $x$-extent $I$, so the whole strip has been cut at $x_0+r_0|I|$, and these vertical
cuts join into a line that spans the square. The nodes of $X$ longer than $w_{\max}$ form a subtree; its children that are not in it
partition $[0,1]$ into intervals of length at most $w_{\max}$, so there are at least
$1/w_{\max}$ of them and at least $1/w_{\max}-1$ split points. With Eq.~(\ref{eq:wbounds}) and
the same argument for $Y$,
\begin{equation}
m\ge2\left(r_{\min}\sqrt{T+1}-1\right).
\label{eq:mlow}
\end{equation}
Equations~(\ref{eq:mup}) and (\ref{eq:mlow}) give $m=a(T)\,T^{1/2}$ with
$2r_{\min}\le a\le2/r_{\min}$ asymptotically, so $\mu=1/2$ exactly for the aligned rule. For the
golden split the bounds are $0.76$ and $5.2$; the measured $a=m/\sqrt{T+1}$ lies between $1.45$
and $1.71$ for $T=10^{3}$--$10^{6}$, and $1.35$--$1.43$ for $r_0=0.3$. The prefactor varies
non-monotonically with $T$ within the bounds, as expected from largest-first division, which
refines the cells in generations whose areas repeat on a geometric scale.

\textit{Other side rules.} Equation~(\ref{eq:mup}) bounds $\mu\le1/2$, but the lower bound uses
the product structure and does not extend. For the anti-aligned rule $m=1$, so $\mu=0$, is
observed, not derived (next section). For the random side the fitted $\mu=0.21\pm0.01$ lies between
the two bounds; we have no derivation of its value.

\section{Anti-aligned rule}\label{sec:anti}

The cell to be cut is the largest one; the cut is perpendicular to its long side. The two
candidate positions are $r_0$ and $1-r_0$ of the extent across the cut. A candidate forms a
crossing at an end if a junction of a stem from the other side of the host ligament lies at
exactly that position on the host. For each candidate the crossings at its two ends are
counted (0, 1 or 2); the candidate with fewer crossings is taken, and a tie goes to $r_0$ on
the low side (left or bottom). The first cut of the square meets the frame only, so it lies
at $x=r_0$. The rule is deterministic.

With this rule the axis Bragg weight of the golden junction set fluctuates between $0.53$ and
$0.62$ for $T=4095$--$1048575$, that of $(5,1)$ between $0.11$ and $0.14$, and that of $(3,2)$
between $0.08$ and $0.11$. Only the first cut spans the square ($m=1$) for all five Pisot
splits up to $T=10^{6}$. The longest straight line other than the first cut has length
$1-r_0$ for all three anti-aligned splits (column longest$_2$ of Table~\ref{tab:geo}) at
every $T$: it is the second cut, and no later line grows beyond it.

\section{Beam model}

\textit{Network.} Each ligament is divided into segments at the junctions it hosts.
Coincident junctions (X-crossings) are merged into a single rigid joint. The frame of the
square is a ligament of the same thickness as the others.

\textit{Tiling.} The division and its three mirror images form a $2\times2$ supercell, which
is tiled periodically; the frame is shared between neighbouring tiles and counted once.

\textit{Elements.} Euler--Bernoulli frame elements with $E=1$ and unit depth: axial stiffness
$EA=E\lambda$, bending stiffness $EI=E\lambda^{3}/12$. All ligaments have the same thickness
$\lambda=\bar\rho/L_{\rm tot}$. A segment shorter than its thickness lies inside a junction
block; its stiffness length is $\max(\ell,\lambda)$. Pinned joints: $EI=0$.

\textit{Effective stiffness.} For each macroscopic strain $\varepsilon\in\{\varepsilon_{xx},
\varepsilon_{yy},\gamma_{xy}\}$ the displacement is the affine field plus a periodic
fluctuation that minimises the energy, $U=U_{\rm aff}+Pw$, with $P$ the periodic map. Then
$C=U^{\rm T}KU/A$ with $A=4$ the supercell area.

\textit{Index.} With the solid density $\rho_s=1$ and $c_0=\sqrt{E/\rho_s}=1$, the
longitudinal index along direction $\phi$ is $n(\phi)=\sqrt{\bar\rho/\Lambda_{\max}(\phi)}$,
with $\Lambda_{\max}$ the largest eigenvalue of the Christoffel matrix of $C$;
$\langle n\rangle$ averages $n(\phi)$ over 72 directions in $[0,\pi)$.

\textit{Exact pinned stiffness.} Equation~(2) of the Letter agrees with the finite-element
$C^{\rm pin}$ to machine precision for aligned, random-side and anti-aligned divisions.

\section{Stretching share}

Rigid joints add the positive semidefinite bending matrix $K^{\rm b}$ to the axial matrix
$K^{\rm a}$, so $C\ge C^{\rm pin}$. The Letter uses
\begin{equation}
s=\frac{\mathrm{tr}\,C^{\rm pin}}{\mathrm{tr}\,C},
\end{equation}
the fraction of the stiffness that survives when the joints are pinned. This is the
criterion of Deshpande, Ashby and Fleck: a framework is bending dominated when it loses its
stiffness on pinning the joints. A second measure is the axial share of the rigid-joint strain
energy, $s_E=\mathrm{tr}(U^{\rm T}K^{\rm a}U)/\mathrm{tr}(U^{\rm T}KU)$. Because the rigid-joint
displacement does not minimise the axial energy alone, $s_E\ge s$.

Table~\ref{tab:T4} gives both at $T=10^{4}$. In the aligned split both are close to one. In
the anti-aligned splits and the uniform split, $s$ is small and falls with $T$
(Table~\ref{tab:size}), while $s_E$ stays between $0.3$ and $0.5$: the members of a
rigid-jointed rectangular framework stretch as well as bend when a T-junction host deflects.
The decrease of $s$ with $T$ at fixed $\bar\rho$ is the size dependence predicted by Eq.~(4)
of the Letter. Fits over $T=300$--$10^{4}$ give $s/(1-s)\propto T^{-\beta}$ with
$\beta=0.50$--$0.53$ (golden and $(3,2)$ anti-aligned), $0.57$--$0.63$ ($(5,1)$ anti-aligned)
and $0.37$--$0.44$ (uniform split), for $\bar\rho=0.05$--$0.2$. The density dependence is
weaker than the $\bar\rho^{-2}$ of Eq.~(4): at $T=10^{4}$, $s/(1-s)\propto\bar\rho^{-1.56}$ to
$\bar\rho^{-1.60}$ for the three anti-aligned splits and the uniform split. The departure is
probably the axial contribution measured by $s_E$, which makes $C-C^{\rm pin}$ grow more slowly
than $\bar\rho^{3}$. The collapse of Fig.~3(c) of the Letter is therefore approximate in
$\bar\rho$ and holds in $T$.

The rigid-joint index grows much more slowly than the pinned ceiling, which grows as
$T^{1/4}$ (Table~\ref{tab:size}): fits give $\langle n\rangle\propto T^{0.06-0.07}$ for the
anti-aligned splits and $T^{0.13}$ for the uniform split at $\bar\rho=0.1$. Both are consistent
with Eq.~(4), since $C\to C^{\rm b}$, independent of $T$, as $s\to0$.

For aligned divisions $m+1\propto L_{\rm tot}$ and $s$ stays above $0.9$ at every size, but
$s/(1-s)$ does not follow $\bar\rho^{-2}$ (exponent $-0.47$ at $T=10^{4}$) and is not monotonic
in $T$. The incomplete parts of the grid lines, which hold $5$--$33\%$ of the ligament length,
carry axial load through the rigid joints, so $C-C^{\rm pin}$ is not a pure bending term. The
Letter applies Eq.~(4) only to $m=1$.

\section{Slenderness and Timoshenko beams}

Lengths are given in units of $1/L_{\rm tot}$, in which a length $\ell$ equals $\ell
L_{\rm tot}/\bar\rho$ thicknesses (Table~\ref{tab:geo}). For $\bar\rho\le0.1$ at most $2.4\%$
of the segments of any anti-aligned split are shorter than $3\lambda$; at $\bar\rho=0.2$ this
remains true only for the golden split. Replacing Euler--Bernoulli by Timoshenko elements, with
shear parameter $\Phi=12EI/(\kappa GA\ell^{2})$, $G=E/[2(1+\nu)]$, changes $\langle n\rangle$
by a few percent (Table~\ref{tab:timo}).

\section{Offsets and the finite-thickness test}

Two stems on opposite sides of a host at distance $\delta$ form a jogged line. For a Meyer set
the difference set is uniformly discrete, so $\delta$ is bounded below in units of the
smallest cell. The bound is approached slowly for the plastic splits, whose minimum offset
still decreases at $T=10^{5}$; the first percentile is stable (Table~\ref{tab:geo}).

The finite-thickness test treats parallel ligaments whose centre lines are closer than
$\lambda$ as one: coordinates within $\lambda$ are merged by single linkage and the spanning
lines are recounted. Table~\ref{tab:snap} gives the largest density at which $m=1$ survives.
Above it spanning lines reappear in numbers that grow with $T$, and the anti-aligned division
crosses over to the aligned class. Offsets and thickness both scale as $T^{-1/2}$, so the
threshold does not drift with $T$ for the golden split. For $(5,1)$ it drifts slowly, from
$0.30$ to $0.25$ between $T=10^{3}$ and $10^{6}$, following the slow decrease of $\delta_{\min}$;
the range $\bar\rho\lesssim0.1$ stated for the plastic splits leaves a margin.

\section{Beyond elasticity: properties set by both classes}

\begin{figure}[t]
\centering
\includegraphics[width=\textwidth]{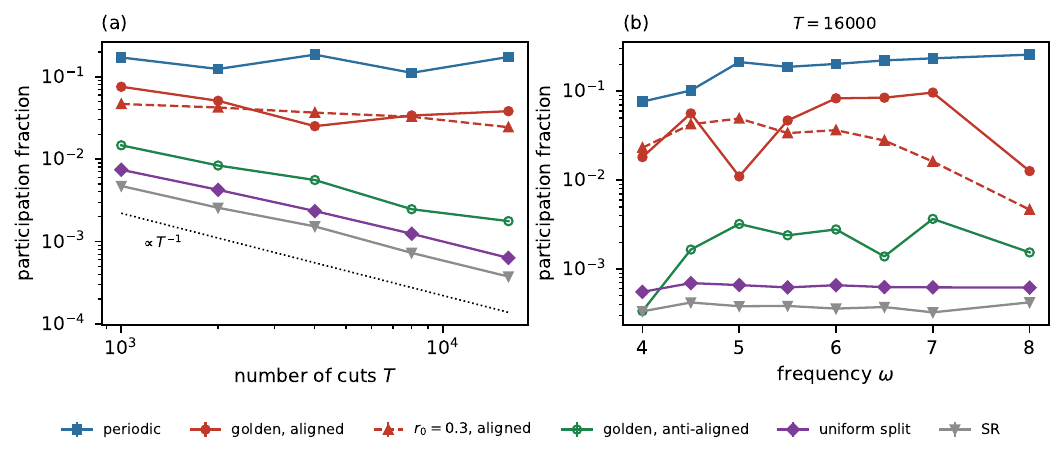}
\caption{Spin waves on magnetic wire networks drawn on the divisions, minimal model of
Eq.~(\ref{eq:spinE}). (a) Participation fraction $p$ of the modes against the number of cuts
$T$: median over the $60$ modes nearest each of eight frequencies $4\le\omega\le8$ (wavelengths
of three to four cell sides), geometric mean over the frequencies. The uniform split and SR are
means of three realisations; their range is smaller than the symbols. The dotted line has slope
$-1$, a mode of fixed length. (b) $p$ at each frequency for $T=16000$.}
\label{fig:spin}
\end{figure}

The two labels of a division have distinct geometric origins. The order class comes from the
arithmetic of $r_0$: it fixes where the junctions lie and therefore the Bragg peaks. The
alignment class comes from the side rule: it fixes which cuts continue each other across a host
(X-crossings) and how many straight lines span the sample. A property that probes only one of
these features follows only one label. Diffraction sees only the order. The long-wavelength
stiffness sees only the alignment (Letter). Waves that travel inside the network at wavelengths
comparable to the cell size are different: the order sets how the junctions scatter, and the
side rule can set along which paths, provided the wave distinguishes a straight continuation from
a turn at a junction. The two properties below should therefore depend on both labels. The elastic
case is a prediction; the spin-wave case is computed in a minimal model (Fig.~\ref{fig:spin}). Waves that do not distinguish a straight continuation,
such as the order parameter of superconducting wires and electrons in single-mode wires, are
treated in the next section. The aligned and anti-aligned golden splits are the controlled pair
for testing them: both are Meyer sets with Bragg peaks and three cell shapes, and they differ
only in their straight lines.

\textit{Elastic waves at finite frequency.} The Letter treats the limit of long wavelength,
where the index is set by the stiffness. At wavelengths of the order of the cell size, Bragg
scattering can open band gaps. Along a spanning line the junctions form a one-dimensional
quasiperiodic sequence, and the gap-labelling theorem places every gap at a value of the
integrated density of states drawn from the module that also gives the Bragg
peaks~\cite{S:bellissard1992}, the same module for both side rules. The theorem fixes where gaps
can open, not which ones open or how wide they are; the peak intensities, which differ between
the side rules (Fig.~2 of the Letter), suggest different widths, but that requires a
calculation. Inside the bands the side rule takes over.
In an aligned division a longitudinal wave can run along a spanning line, a continuous beam
loaded at its junctions, as in a one-dimensional quasiperiodic chain. In an anti-aligned
division every straight path ends at a T-junction on a perpendicular beam, where the
longitudinal wave is converted into flexural motion. The prediction is guided propagation for
the aligned division and scattered, possibly localised, propagation for the anti-aligned one;
the gaps of a single line may be filled in the planar network, as argued for spin waves below. The Bloch-wave
calculation on the framed periodic tiling used for scale-rich metamaterials
(\texttt{beyond/blochsweep.py}) gives the dispersion and the plane-wave content of each mode and
can test this directly.

\textit{Spin waves in magnetic wire networks.} In thin ferromagnetic nanowires the shape
anisotropy aligns the magnetisation $\mathbf m$, with $|\mathbf m|=1$, with the wire tangent
$\mathbf t$, and spin waves are small precessions of $\mathbf m$ about $\mathbf t$. Unlike the
scalar $\psi$ of Eq.~(\ref{eq:qgraph}), $\mathbf m$ is tied to the direction of the wire. In the
frame of a planar wire, with normal $\mathbf n$, binormal $\mathbf b$ and curvature $\kappa$,
write $\mathbf m=m_t\mathbf t+m_n\mathbf n+m_b\mathbf b$. The exchange energy
$A\int|\partial_s\mathbf m|^2ds$ then contains
\begin{equation}
\partial_s\mathbf m=\left(\partial_s m_t-\kappa m_n\right)\mathbf t
+\left(\partial_s m_n+\kappa m_t\right)\mathbf n+\partial_s m_b\,\mathbf b .
\label{eq:frenet}
\end{equation}
The term $\kappa m_t$, with $m_t\approx1$, acts on the precessing components $m_n$ and $m_b$ as
an effective field, so bending a wire changes its spin waves~\cite{S:gaididei2014,S:sheka2015}, and
the deformation of Eq.~(\ref{eq:bend}) is not a symmetry here. A path that turns by an angle
$\varphi$ at a junction carries a concentrated curvature, $\kappa=\varphi\,\delta(s)$. Along a
straight continuation, $\varphi=0$, there is no geometric scattering. At a turn by $\pi/2$ the
in-plane precession $m_n$ of one wire becomes the longitudinal component of the next, which
carries no spin wave, so every T-junction scatters strongly. Spanning lines are therefore channels
for spin waves, as they are load paths in elasticity, and the alignment class sets how far spin
waves propagate. The same turns pin the domain walls that reverse the magnetisation, so reversal
can run along the spanning lines of an aligned network, whereas in an anti-aligned network it is
bounded by the lengths of the straight segments.

The order class enters through the positions of the junctions, and a minimal model shows how the
two classes combine. Write the precession as $\mathbf m-\mathbf t=u\,\mathbf n+w\,\mathbf b$ and
require $\mathbf m$ to be continuous at every junction. The out-of-plane component $w$ takes one
value at a junction, whatever the angles, and obeys a scalar problem of the type of
Eqs.~(\ref{eq:qgraph}) and (\ref{eq:kirchhoff}), which is blind to the alignment class. The
in-plane component $u$ passes a junction only along a straight continuation: at a crossing each
line keeps its own $u$, and at a T-junction the bar carries $u$ through while the stem ends
freely. The $u$ problem is therefore a set of independent wires, one per maximal straight line.
Precession couples $u$ and $w$ on every wire, so a mode extends only where both problems allow it.
Along one straight line, each junction scatters the mode through $w$, and the line is a
one-dimensional chain of scatterers. With random spacings the chain localises the mode within a
length $\xi$ that does not grow with the sample~\cite{S:ishii1973}; with periodic or quasiperiodic
spacings the states are extended or critical~\cite{S:kohmoto1983}. The extent of a mode is then set
by the shorter of the line length, fixed by the alignment class, and $\xi$, fixed by the order
class. The largest extent requires both long lines and ordered spacings, and removing either
shortens it.

Spectral gaps are less robust. Along a single quasiperiodic line the gap-labelling theorem places
every gap at a value of the integrated density of states drawn from the module that also gives
the Bragg peaks~\cite{S:bellissard1992}. A planar network, however, contains many lines in two
orientations, each with a different stretch of the sequence, and $w$ couples them; their bands
overlap and can fill the gaps of the single line.

We solved this model on the divisions of Fig.~\ref{fig:classes}, with energy
\begin{equation}
E=\frac12\sum_{\rm wires}\int\left[u'^2+w'^2+a\,u^2+b\,w^2\right]ds ,
\label{eq:spinE}
\end{equation}
exchange plus shape anisotropy, $b=4a$, lengths in units of the mean cell side, and linear
finite elements along the wires. The frame is removed, so cuts end freely at the sample edge.
Precession gives $K_u u=\omega Gw$ and $K_w w=\omega G^{\rm T}u$, with $K_u$, $K_w$ the stiffness
matrices of the two components and $G$ their overlap. The participation fraction $p$ of a mode is
the fraction of the total wire length that it occupies.

Figure~\ref{fig:spin}(a) separates the four corners of the classification. In the three
non-aligned divisions $p\propto T^{-1}$: the modes have a fixed length and are localised. In the
aligned divisions $p$ decays far more slowly, and in the periodic grid not at all. Within each
alignment class the order class sets the extent. The anti-aligned golden split has modes two to
three times longer than the uniform split and SR at the same $T$. Among the aligned divisions, the split
with $r_0=0.3$ decays steadily, as expected once the sample exceeds $\xi$, whereas the aligned
golden split stops decaying beyond $T\approx4000$. In the aligned golden split $p$ varies by an
order of magnitude between nearby frequencies [Fig.~\ref{fig:spin}(b)], as the critical states of
a quasiperiodic chain do; in the random divisions it does not depend on frequency. No spectral gap
persists as $T$ grows: the widest gap of the aligned golden split at $T=1000$ is filled at
$T=2000$. The model reduces the dipolar interaction between wires to shape anisotropy and treats
each junction as a point where $\mathbf m$ is continuous; within it, both labels set how far spin
waves travel (\texttt{classes/spinwave.py}, \texttt{spinwave\_avg.py}).

\section{Beyond elasticity: properties set by order}\label{sec:negative}

Two classic wave problems on wire networks are blind to
the alignment class by construction: the order parameter $\psi$ of a superconducting wire network
near its transition, and the wavefunction of an electron in a network of single-mode quantum
wires. Both are scalar waves on wires thinner than the wavelength. On each wire $\psi$ obeys
\begin{equation}
-D_s^{2}\psi=k^{2}\psi ,\qquad D_s=\frac{d}{ds}-\frac{2\pi i}{\Phi_0}A_s ,
\label{eq:qgraph}
\end{equation}
with $s$ the arc length, $A_s$ the tangential vector potential and $\Phi_0$ the flux
quantum~\cite{S:degennes1981,S:alexander1983}. At each junction $j$,
\begin{equation}
\psi_e(j)=\psi_{e'}(j),\qquad \sum_{e\ni j}D_{s_e}\psi_e\big|_j=0 ,
\label{eq:kirchhoff}
\end{equation}
for all wires $e,e'$ that meet at $j$, with each $s_e$ measured away from $j$: $\psi$ is
continuous and the current is conserved. No angle appears in Eqs.~(\ref{eq:qgraph}) and
(\ref{eq:kirchhoff}).

The consequence is seen by deforming the network like a net of strings. Move the junctions and
bend the wires, keeping the length of every wire and the area of every cell. The arc length on
each wire is unchanged, so the only change is $A_s\to A'_s$. Let
\begin{equation}
\chi(x)=\frac{2\pi}{\Phi_0}\int_{x_0}^{x}\left(A'_s-A_s\right)ds ,
\label{eq:bend}
\end{equation}
integrated along the wires from a reference point $x_0$ to the point $x$. Around every cell the
integral is $B$ times the change of the cell area, which vanishes, so $\chi$ is the same along
every path and is single-valued. Then $D'_s(e^{i\chi}\psi)=e^{i\chi}D_s\psi$, and
$\psi'=e^{i\chi}\psi$ solves Eqs.~(\ref{eq:qgraph}) and (\ref{eq:kirchhoff}) in the deformed
network with the same $k^2$ and the same $|\psi|^2$. The spectrum, $T_c(B)$ and the localisation
of every state are therefore functions of the wire lengths, the connectivity and the cell areas
alone. The deformation can bend every straight line of the network, so the alignment class
drops out; what survives are the lengths and areas, which the order class sets through $r_0$.
In elasticity the same deformation is not allowed: a bent bar carries load by bending, not by
stretching, and the stiffness changes. The only trace of alignment left in
Eqs.~(\ref{eq:qgraph}) and (\ref{eq:kirchhoff}) is local connectivity: where an aligned division
has an X-crossing, an anti-aligned one has two T-junctions close together. This can change
prefactors but not the positions of features set by the cell areas, nor the scaling with $T$.

\begin{table}[h]\caption{Rigid-joint beam model at $T=10^{4}$ (uniform split: one realisation; over three realisations at $T=3000$ the relative spread is below $2\%$ in $\langle n\rangle$ and $3\%$ in $s$). $\langle n\rangle$: direction-averaged index; $s=\mathrm{tr}\,C^{\rm pin}/\mathrm{tr}\,C$; $s_E$: axial part of the rigid-joint strain energy.}\label{tab:T4}
\begin{ruledtabular}\begin{tabular}{lccccccccc}
 & \multicolumn{3}{c}{$\bar\rho=0.05$} & \multicolumn{3}{c}{$\bar\rho=0.1$} & \multicolumn{3}{c}{$\bar\rho=0.2$} \\
rule & $\langle n\rangle$ & $s$ & $s_E$ & $\langle n\rangle$ & $s$ & $s_E$ & $\langle n\rangle$ & $s$ & $s_E$ \\ \hline
golden, aligned & 1.84 & 0.953 & 0.99 & 1.82 & 0.936 & 0.99 & 1.80 & 0.914 & 0.98 \\
golden, anti & 8.01 & 0.352 & 0.41 & 5.09 & 0.143 & 0.32 & 3.24 & 0.058 & 0.41 \\
(5,1), anti & 8.61 & 0.401 & 0.46 & 5.59 & 0.170 & 0.34 & 3.59 & 0.071 & 0.42 \\
(3,2), anti & 7.52 & 0.323 & 0.38 & 4.66 & 0.125 & 0.29 & 2.92 & 0.050 & 0.41 \\
uniform split & 10.18 & 0.541 & 0.60 & 7.12 & 0.267 & 0.41 & 4.71 & 0.117 & 0.41 \\
\end{tabular}\end{ruledtabular}\end{table}
\begin{table}[h]\caption{Size dependence at $\bar\rho=0.1$: rigid-joint $\langle n\rangle$, pinned ceiling $n_{\max,x}$ and stretching share $s$ (uniform split: mean of three realisations for $T<10^4$).}\label{tab:size}
\begin{ruledtabular}\begin{tabular}{lcccccccc}
rule & \multicolumn{2}{c}{$T=300$} & \multicolumn{2}{c}{$T=1000$} & \multicolumn{2}{c}{$T=3000$} & \multicolumn{2}{c}{$T=10000$} \\
 & $\langle n\rangle$, $n_{\max,x}$ & $s$ & $\langle n\rangle$, $n_{\max,x}$ & $s$ & $\langle n\rangle$, $n_{\max,x}$ & $s$ & $\langle n\rangle$, $n_{\max,x}$ & $s$ \\ \hline
golden, aligned & 1.78, 1.65 & 0.952 & 1.74, 1.76 & 0.997 & 1.78, 1.79 & 0.993 & 1.82, 1.87 & 0.936 \\
golden, anti & 3.96, 5.96 & 0.497 & 4.55, 8.05 & 0.358 & 4.85, 10.59 & 0.235 & 5.09, 14.37 & 0.143 \\
(5,1), anti & 4.46, 6.10 & 0.621 & 4.99, 8.24 & 0.426 & 5.15, 10.86 & 0.262 & 5.59, 14.65 & 0.170 \\
(3,2), anti & 3.75, 5.93 & 0.465 & 4.15, 8.02 & 0.311 & 4.49, 10.56 & 0.212 & 4.66, 14.28 & 0.125 \\
uniform split & 4.49, 6.28 & 0.605 & 5.59, 8.47 & 0.517 & 6.52, 11.14 & 0.407 & 7.12, 15.04 & 0.267 \\
\end{tabular}\end{ruledtabular}\end{table}
\begin{table}[h]\caption{Relative change of $\langle n\rangle$ from Euler--Bernoulli to Timoshenko beams ($\nu=0.3$, $\kappa=5/6$), maximum over $T=300$--$10^{4}$.}\label{tab:timo}
\begin{ruledtabular}\begin{tabular}{lcc}rule & $\bar\rho=0.2$ & $\bar\rho=0.4$ \\ \hline
golden, aligned & 0.1\% & 0.4\% \\
golden, anti & 2.1\% & 5.5\% \\
(5,1), anti & 2.3\% & 5.6\% \\
(3,2), anti & 3.1\% & 7.1\% \\
uniform split & 1.9\% & 4.7\% \\
\end{tabular}\end{ruledtabular}\end{table}
\begin{table}[h]\caption{Geometry in units of $1/L_{\rm tot}$, so that a length $\ell$ equals $\ell L_{\rm tot}/\bar\rho$ thicknesses. Segments between consecutive joints: minimum and median; fraction shorter than $3\lambda$ at $\bar\rho=0.1$ and $0.2$. Offsets $\delta$ between opposite stems on a host: minimum and first percentile.}\label{tab:geo}
\begin{ruledtabular}\begin{tabular}{lcccccccc}
rule & $T$ & $\ell_{\min}$ & $\ell_{\rm med}$ & $f_{<3\lambda}(0.1)$ & $f_{<3\lambda}(0.2)$ & $\delta_{\min}$ & $\delta_{1\%}$ & longest$_2$ \\ \hline
golden, anti & $10^{3}$ & 0.32 & 1.34 & 0.000 & 0.019 & 0.32 & 0.51 & 0.618 \\
golden, anti & $10^{4}$ & 0.39 & 1.66 & 0.000 & 0.005 & 0.39 & 0.39 & 0.618 \\
golden, anti & $10^{5}$ & 0.47 & 1.24 & 0.000 & 0.013 & 0.47 & 0.47 & 0.618 \\
(5,1), anti & $10^{3}$ & 0.14 & 1.29 & 0.021 & 0.146 & 0.14 & 0.18 & 0.755 \\
(5,1), anti & $10^{4}$ & 0.11 & 1.35 & 0.021 & 0.157 & 0.11 & 0.19 & 0.755 \\
(5,1), anti & $10^{5}$ & 0.08 & 1.39 & 0.024 & 0.160 & 0.08 & 0.19 & 0.755 \\
(3,2), anti & $10^{3}$ & 0.30 & 1.22 & 0.001 & 0.158 & 0.30 & 0.40 & 0.570 \\
(3,2), anti & $10^{4}$ & 0.24 & 1.28 & 0.000 & 0.168 & 0.24 & 0.42 & 0.570 \\
(3,2), anti & $10^{5}$ & 0.18 & 1.32 & 0.000 & 0.177 & 0.18 & 0.32 & 0.570 \\
golden, aligned & $10^{3}$ & 0.83 & 2.16 & 0.000 & 0.000 & 0.83 & 0.89 & 1.000 \\
golden, aligned & $10^{4}$ & 1.03 & 1.67 & 0.000 & 0.000 & 1.03 & 1.03 & 1.000 \\
golden, aligned & $10^{5}$ & 1.24 & 2.01 & 0.000 & 0.000 & 1.24 & 1.24 & 1.000 \\
\end{tabular}\end{ruledtabular}\end{table}
\begin{table}[h]\caption{Finite-thickness test: largest $\bar\rho$ (step $0.05$) at which merging parallel ligaments closer than $\lambda$ leaves $m=1$.}\label{tab:snap}
\begin{ruledtabular}\begin{tabular}{lcccc}rule & $T=10^{3}$ & $10^{4}$ & $10^{5}$ & $10^{6}$ \\ \hline
golden, anti & 0.50 & 0.60 & 0.75 & 0.55 \\
(5,1), anti & 0.30 & 0.30 & 0.25 & 0.25 \\
(3,2), anti & 0.35 & 0.40 & 0.30 & 0.30 \\
\end{tabular}\end{ruledtabular}\end{table}

\makeatletter
\def\NAT@bibsetnum#1{\setlength{\topsep}{\z@}\NATx@bibsetnum{\ref{LastBibItemS}}}%
\def\endthebibliography{\auto@bib@innerbib\edef\@currentlabel{\arabic{NAT@ctr}}\label{LastBibItemS}\endNAT@thebibliography\aftergroup\auto@bib@empty}%
\makeatother

\end{document}